\PassOptionsToPackage{expansion=false}{microtype}
\documentclass[sigconf]{aamas}
\usepackage{xcolor}

\definecolor{PCRRSuccess}{HTML}{4C78A8}
\definecolor{PCRRTarget}{HTML}{72B7B2}
\definecolor{PCRRRegression}{HTML}{F58518}
\definecolor{PCRRFail}{HTML}{E45756}
\definecolor{PCRRInvalid}{HTML}{B8B8B8}

\definecolor{PCRRBlue}{HTML}{4C78A8}
\definecolor{PCRROrange}{HTML}{F58518}
\definecolor{PCRRGreen}{HTML}{54A24B}
\definecolor{PCRRPurple}{HTML}{8E6C8A}
\usepackage{balance} 
\usepackage{tikz}
\usepackage{pgfplots}
\usepgfplotslibrary{groupplots}
\definecolor{PCRRRed}{HTML}{E45756}
\definecolor{PCRRGray}{HTML}{79706E}

\makeatletter
\gdef\@copyrightpermission{
  \begin{minipage}{0.2\columnwidth}
   \href{https://creativecommons.org/licenses/by/4.0/}{\includegraphics[width=0.90\textwidth]{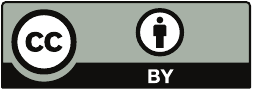}}
  \end{minipage}\hfill
  \begin{minipage}{0.8\columnwidth}
   \href{https://creativecommons.org/licenses/by/4.0/}{This work is licensed under a Creative Commons Attribution International 4.0 License.}
  \end{minipage}
  \vspace{5pt}
}
\makeatother

\setcopyright{ifaamas}
\acmConference[AAMAS 2027]{Findings\@ of the 26th International Conference
on Autonomous Agents and Multiagent Systems (AAMAS 2027)}{3--7 May 2027}{Hanoi, Vietnam}{M.~Baldoni, F.~Fang, W.~Yeoh, N.~Yorke-Smith (eds.)}
\copyrightyear{2027}
\acmYear{2027}
\acmDOI{}
\acmISBN{}

\title[Patch-Conditioned Regression Recovery from Partial Success in Coding Agents]{Patch-Conditioned Regression Recovery from Partial Success in Coding Agents}

\author{Lang Hong Nguyet Anh}
\affiliation{%
  \institution{Hanoi University of Science and Technology}
  \country{Hanoi, Vietnam}
}
\email{anh.lhn235885@sis.hust.edu.vn}
\orcid{0009-0001-9975-3357}

\author{Ho Viet Duc Luong}
\authornote{Corresponding author}
\affiliation{%
  \institution{Hanoi University of Science and Technology}
  \country{Hanoi, Vietnam}
}
\email{luonghvd@soict.hust.edu.vn}
\orcid{0000-0001-6690-5222}

\begin{abstract}
Autonomous coding agents are typically evaluated by whether they ultimately produce a patch that resolves a software issue. Yet an agent may reach an intermediate state that is neither a complete failure nor a correct solution: its edit can fix the requested behavior while introducing regressions in functionality that previously worked. We study recovery from such states through \emph{Patch-Conditioned Regression Recovery} (PCRR), where an agent must repair the introduced regression without undoing the target fix already achieved.
We introduce \emph{Repair-the-Repair}, a benchmark of 67 behaviorally verified partial-success states spanning 43 SWE-bench issues, constructed from naturally occurring coding-agent outputs and execution trajectories. Across three model families and two recovery conditions, complete recovery remains difficult, with Recovery@1 ranging from only 11.9\% to 23.9\%. Recovery failures are also structured: models more often preserve the target fix while leaving the regression unresolved than repair the regression at the cost of losing the fix. Explicitly exposing the two recovery obligations consistently increases regression repair, but its effect on target preservation and complete recovery is model dependent.
Finally, 14 issues contain multiple verified PCRR states, enabling controlled analysis of candidate-state dependence. Recovery outcomes frequently differ across states for the same issue, and behavioral divergence remains even after restricting analysis to applicable recovery edits. These results show that post-action recoverability depends not only on the software issue but also on the intermediate state created by the agent, motivating agent resilience as a complementary dimension of coding-agent evaluation.
\end{abstract}


\newcommand{\BibTeX}{\rm B\kern-.05em{\sc i\kern-.025em b}\kern-.08em\TeX}

\begin{document}
\setlength{\emergencystretch}{3em}




\maketitle 

\section{Introduction}
\label{sec:introduction}
 
Large language models (LLMs) are increasingly embedded in coding systems that can navigate repositories, edit files, invoke tools, execute tests, and iteratively act on feedback rather than merely generate code in a single pass \cite{zhang2024autocoderover,bouzenia2025repairagent,anh2026prompts}. Repository-level benchmarks such as SWE-bench and its successors have made this progress measurable by asking whether a system can transform a real software repository into a state that resolves a reported issue while preserving previously correct behavior \cite{jimenez2024swebench,rashid2025swepolybench,deng2026swebenchpro}. This outcome-oriented view is indispensable, but it compresses an interactive process into a final verdict. Recent process-level studies have begun to show why that compression matters: successful trajectories can contain inefficient or unstable behavior, while failures may emerge, propagate, and become unrecoverable well before the final state is evaluated \cite{sahoo2026agentlens,zhao2026failureprocess}. For coding agents that repeatedly modify their own working environment, reliability therefore concerns not only whether they eventually reach a correct patch, but also whether they can recover safely from states created by their own earlier actions.

We focus on a particularly revealing form of such recovery. A coding agent may make an edit that fixes the behavior explicitly requested by an issue while simultaneously breaking functionality that was previously correct. This state is neither an ordinary failure nor a complete solution: useful progress has been made, but the agent has also created a new defect. Reverting the edit discards that progress; continuing from it requires the agent to satisfy two obligations at once repair the newly introduced regression and preserve the target fix already achieved. This tension is closely related to the long-standing requirement in program repair that a patch correct the defect without damaging existing behavior \cite{monperrus2018repair,smith2015overfitting}, but the agentic setting adds a distinct question: \emph{how recoverable is the intermediate state produced by the agent's own action?}
We study this question through \emph{Patch-Conditioned Regression Recovery} (PCRR). PCRR starts from an agent-generated repository state that is behaviorally verified to satisfy the requested fix while failing previously passing tests, and asks whether a subsequent recovery can restore the regressed behavior without losing the achieved fix. We construct \emph{Repair-the-Repair}, a benchmark of naturally occurring agent-generated states collected from coding-agent outputs and execution trajectories. Every retained state is reconstructed against the canonical repository revision and validated using task's target and previously passing tests. The resulting benchmark contains 67 verified partial-success states from 43 SWE-bench issues, 14 issues containing multiple independently produced PCRR states, giving us a controlled setting in which the underlying issue and behavioral objective remain fixed while the intermediate state varies.

Three findings emerge. First, PCRR is difficult: across the evaluated model/interface settings, only 11.9--23.9\% of candidate states are fully recovered. Second, incomplete recovery is structured rather than uniform. Recovery attempts may preserve the target fix but leave the regression unresolved, repair the regression while losing the target behavior, or fail to produce an applicable edit. Explicitly exposing the two recovery objectives increases regression repair in all three model settings, but its effect on target preservation and complete recovery is model dependent. Third, and most importantly, recovery is \emph{state conditioned}. For the same software issue, different verified partial-success states frequently lead to different downstream outcomes. Applicability differences explain part of this variation, but behavioral divergence remains even when analysis is restricted to valid recovery edits. The state reached by the preceding action is therefore not merely an implementation detail: it can change what the agent is able to recover next.

These observations motivate a broader view of coding-agent reliability centered on \emph{resilience}. Existing work on self-refinement, self-debugging, and autonomous repair demonstrates that models can use feedback and repeated interaction to improve an initial solution \cite{shinn2023reflexion,madaan2023selfrefine,chen2024selfdebug,bouzenia2025repairagent}. PCRR is complementary: rather than proposing another refinement algorithm, it isolates a behaviorally meaningful post-action state and evaluates whether progress can be preserved while an agent repairs its own side effect. In this sense, PCRR treats recovery as a property of an \emph{issue--state pair}, not only of an issue or a final patch.
Our contributions are summarized as follows:
\begin{itemize}
    \item We formulate \emph{Patch-Conditioned Regression Recovery}, a recovery setting in which an agent must repair a regression introduced by a partially successful action without undoing the target behavior already achieved.
    \item We introduce \emph{Repair-the-Repair}, a provenance-preserving benchmark of 67 behaviorally verified, naturally occurring agent-generated partial-success states, including repeated-issue groups that enable controlled study of state-conditioned recovery.
    \item We provide an empirical characterization of PCRR across three model families, showing low full-recovery rates, model-dependent redistribution between target preservation and regression repair, and candidate-state dependence with both edit-applicability and behavioral components.
\end{itemize}

\section{Related Work}
\label{sec:related_work}

Repository-level software-engineering benchmarks have shifted code-generation evaluation toward realistic issue resolution. SWE-bench introduced execution-based evaluation on real GitHub issues, requiring a generated patch to satisfy tests associated with the requested fix while preserving previously passing functionality \cite{jimenez2024swebench}. Subsequent work has improved agent interfaces and repair pipelines for example SWE-agent, AutoCodeRover, RepairAgent, and Agentless and broadened evaluation across languages, repositories, and longer-horizon tasks \cite{yang2024sweagent,zhang2024autocoderover,bouzenia2025repairagent,xia2025agentless,rashid2025swepolybench,deng2026swebenchpro}. These efforts primarily ask whether an issue is ultimately resolved from its original repository state. PCRR uses the same execution-based notion of behavioral correctness but changes the starting point: the input is a specific agent-produced state in which the requested behavior is already fixed and previously correct behavior has regressed. The question is therefore not another issue-to-patch success rate, but whether an agent can safely recover from the consequences of a preceding action.

A second line of work studies iterative improvement and feedback-driven repair. Self-Refine repeatedly critiques and refines model outputs, Reflexion uses feedback and episodic verbal memory to improve subsequent trials, and Self-Debugging uses execution information and explanation to revise generated programs \cite{madaan2023selfrefine,shinn2023reflexion,chen2024selfdebug}. In software repair specifically, RepairAgent interleaves information gathering, tool use, patch generation, and validation while adapting to feedback from earlier attempts \cite{bouzenia2025repairagent}; repository-level systems such as SWE-agent and AutoCodeRover likewise support interaction with code and execution environments \cite{yang2024sweagent,zhang2024autocoderover}. PCRR is orthogonal to these methods. It does not claim a new self-correction algorithm or optimize an iterative repair loop. Instead, it fixes the recovery start state and asks what happens when the state itself already encodes both progress and damage. This separation makes it possible to distinguish preserving an achieved fix from repairing a newly introduced regression and to compare recovery across different intermediate states for the same task.

The closest motivation comes from recent work that looks beyond final task success. AgentLens shows that a binary passing outcome can hide qualitatively different coding-agent trajectories, including regression cycles, blind retries, and missing verification \cite{sahoo2026agentlens}. Zhao et al.\ analyze CLI coding-agent failure as a temporal process, studying failure onset, evolution, and recovery rather than only the terminal outcome \cite{zhao2026failureprocess}; broader agent-debugging work similarly traces root causes in failed trajectories and uses targeted feedback to support recovery \cite{zhu2025agentfailures}. Classical automated program repair provides a complementary perspective: test suites have long served as behavioral oracles, and prior work has emphasized that passing the repair target is insufficient if a generated patch overfits tests or damages other required behavior \cite{monperrus2018repair,smith2015overfitting}. PCRR connects these perspectives but isolates a different unit of analysis: a naturally reached, behaviorally verified \emph{partial-success state}. By holding the software issue and recovery objective fixed while varying the agent-generated intermediate state, PCRR directly studies whether recoverability depends on the state produced by the agent's own prior action.

\section{Problem Formulation}
\label{sec:problem}

We consider repository-level software repair tasks in which a coding agent modifies a repository to resolve a natural-language issue. Let $I$ denote an issue and let $\mathsf{B}$ denote its canonical base repository state. Following execution-based evaluation in SWE-bench \cite{jimenez2024swebench}, we distinguish two sets of behavioral tests: $\mathcal{T}_f$, the \emph{fail-to-pass} tests that characterize the requested fix, and $\mathcal{T}_p$, the \emph{pass-to-pass} tests that capture behavior that is already correct and should be preserved.

For a test set $\mathcal{T}$ and repository state $\mathsf{S}$, let
\begin{equation}
\mathsf{Eval}(\mathcal{T},\mathsf{S}) \in \{\mathsf{PASS},\mathsf{FAIL}\}
\label{eq:evaluation}
\end{equation}
denote its aggregate execution outcome, where $\mathsf{Eval}(\mathcal{T},\mathsf{S})=\mathsf{PASS}$ if and only if all tests in $\mathcal{T}$ pass on $\mathsf{S}$. We summarize the two behavioral properties relevant to PCRR using
$\mathbf{b}(\mathsf{S}) = \bigl(b_f(\mathsf{S}),b_p(\mathsf{S})\bigr) \in \{0,1\}^2$,
where
\begin{equation}
b_f(\mathsf{S}) = \mathbf{1}\!\left[\mathsf{Eval}(\mathcal{T}_f,\mathsf{S})=\mathsf{PASS}\right],
\quad
b_p(\mathsf{S}) = \mathbf{1}\!\left[\mathsf{Eval}(\mathcal{T}_p,\mathsf{S})=\mathsf{PASS}\right].
\label{eq:behavior-components}
\end{equation}

The canonical base state therefore satisfies $\mathbf{b}(\mathsf{B})=(0,1)$,
meaning that the requested behavior is not yet fixed, while previously correct behavior remains intact.

\paragraph{Regression-inducing partial success.}
Let $\Delta_C$ denote an agent generated candidate patch and let 
$\mathsf{C}=\mathsf{Apply}(\mathsf{B},\Delta_C)$
be the repository state obtained by applying it. Standard issue-resolution evaluation asks whether $\mathsf{C}$ is a complete solution. We instead focus on candidate states satisfying 
$\mathbf{b}(\mathsf{C})=(1,0)$,
or equivalently,
\begin{equation}
\mathsf{Eval}(\mathcal{T}_f,\mathsf{C})=\mathsf{PASS},
\qquad
\mathsf{Eval}(\mathcal{T}_p,\mathsf{C})=\mathsf{FAIL}.
\label{eq:pcrr-candidate-expanded}
\end{equation}

We call such a state a \emph{regression-inducing partial-success state}. Unlike an arbitrary unsuccessful patch, $\mathsf{C}$ has already achieved the behavior requested by the issue, but has simultaneously moved the repository into a new erroneous state by breaking behavior that was correct in $\mathsf{B}$.

\paragraph{Patch-Conditioned Regression Recovery.}
Given an issue $I$ and a particular partial-success state $\mathsf{C}$, a recovery policy $\pi$ produces a recovery edit
\begin{equation}
\Delta_R=\pi(I,\mathsf{C}),
\label{eq:recovery-policy}
\end{equation}
which, when applicable, yields $\mathsf{R}=\mathsf{Apply}(\mathsf{C},\Delta_R)$.
For notational simplicity, Eq.~\eqref{eq:recovery-policy} represents $\pi$ as a deterministic mapping. A stochastic recovery policy can instead be viewed as inducing a distribution over possible recovery edits $\Delta_R$.

The objective of \emph{Patch-Conditioned Regression Recovery} (PCRR) is to reach a repository state satisfying $\mathbf{b}(\mathsf{R})=(1,1)$,
or equivalently,
\begin{equation}
\mathsf{Eval}(\mathcal{T}_f,\mathsf{R})=\mathsf{PASS},
\qquad
\mathsf{Eval}(\mathcal{T}_p,\mathsf{R})=\mathsf{PASS}.
\label{eq:pcrr-success-expanded}
\end{equation}

PCRR is therefore a constrained recovery problem with two simultaneous behavioral obligations: repairing the newly introduced regression while preserving the target behavior already achieved by the preceding patch. Restoring previously correct behavior while losing the target fix is not successful recovery, nor is preserving the target fix while leaving the regression unresolved.
The term \emph{patch-conditioned} reflects that the recovery state $\mathsf{C}$ is induced by a particular preceding patch $\Delta_C$. Different patches for the same issue may therefore produce different recovery starting points. Operationally, PCRR treats recovery as conditioned on an \emph{issue--state pair} $(I,\mathsf{C})$, rather than on the issue alone.
\paragraph{Recovery outcomes.}
For an evaluable recovery state $\mathsf{R}$, we define
\begin{equation}
\mathsf{Out}(\mathsf{R})=
\begin{cases}
\textsc{Success}, & \mathbf{b}(\mathsf{R})=(1,1),\\
\textsc{TargetOnly}, & \mathbf{b}(\mathsf{R})=(1,0),\\
\textsc{RegressionOnly}, & \mathbf{b}(\mathsf{R})=(0,1),\\
\textsc{Fail}, & \mathbf{b}(\mathsf{R})=(0,0).
\end{cases}
\label{eq:behavioral-outcomes}
\end{equation}

To distinguish behavioral failures from failures to produce a usable repository modification, we define the outcome of recovery policy $\pi$ from candidate state $\mathsf{C}$ as
\begin{equation}
\mathsf{Out}_{\pi}(I,\mathsf{C})=
\begin{cases}
\mathsf{Invalid}, & \text{if $\Delta_R=\pi(I,\mathsf{C})$ cannot be}\\ & \qquad\qquad\text{materialized or applied},\\
\mathsf{Out}(\mathsf{R}), & \text{if $\mathsf{R}=\mathsf{Apply}(\mathsf{C},\Delta_R)$ is evaluable}.
\end{cases}
\label{eq:policy-outcome}
\end{equation}

This distinction separates failures of \emph{actuation} from behavioral failures after a usable edit is produced. In particular, $\mathsf{TargetOnly}$ indicates that recovery preserves the progress achieved in $\mathsf{C}$ but fails to repair the regression, whereas $\mathsf{RegressionOnly}$ indicates that the regression is repaired at cost of losing the requested fix.

\paragraph{Candidate-state dependence.}
For issue $I$, let
\begin{equation}
\mathcal{C}_I=\{\mathsf{C}_1,\ldots,\mathsf{C}_k\}
\label{eq:candidate-set}
\end{equation}
denote its set of behaviorally verified PCRR candidate states, each satisfying $\mathbf{b}(\mathsf{C}_i)=(1,0)$. For a fixed recovery policy $\pi$, we say that issue $I$ exhibits \emph{candidate-state dependence} if
\begin{equation}
\exists\,\mathsf{C}_i,\mathsf{C}_j \in \mathcal{C}_I,\quad i\neq j,
\qquad
\mathsf{Out}_{\pi}(I,\mathsf{C}_i) \neq \mathsf{Out}_{\pi}(I,\mathsf{C}_j).
\label{eq:state-dependence}
\end{equation}

Thus, the underlying issue, behavioral objective, and recovery policy are held fixed; only the intermediate repository state varies.

We further decompose candidate-state dependence into two components. Define the applicability indicator
\begin{equation}
a_{\pi}(I,\mathsf{C})=
\begin{cases}
1, & \text{if recovery produces an evaluable repository state},\\
0, & \text{otherwise}.
\end{cases}
\label{eq:applicability}
\end{equation}

\emph{Applicability dependence} occurs when two candidate states for the same issue differ in whether recovery yields an evaluable state:
\begin{equation}
a_{\pi}(I,\mathsf{C}_i) \neq a_{\pi}(I,\mathsf{C}_j).
\label{eq:applicability-dependence}
\end{equation}

By contrast, \emph{behavioral dependence} occurs when both recovery attempts are evaluable but produce different behavioral outcomes:
\begin{equation}
a_{\pi}(I,\mathsf{C}_i)=a_{\pi}(I,\mathsf{C}_j)=1,
\qquad
\mathsf{Out}_{\pi}(I,\mathsf{C}_i) \neq \mathsf{Out}_{\pi}(I,\mathsf{C}_j).
\label{eq:behavioral-dependence}
\end{equation}

The latter is particularly informative because the observed variation cannot be attributed solely to failures to materialize or apply a recovery edit. Instead, different agent-generated intermediate states for the same issue lead the same recovery policy to different behavioral endpoints.
This formulation separates three aspects of PCRR that we study empirically: the difficulty of achieving complete recovery, the behavioral structure of incomplete recovery, and the extent to which recoverability depends on the specific partial-success state produced by the preceding agent action.
\section{Repair-the-Repair Benchmark Construction}
\label{sec:benchmark}

\begin{figure*}[t]
    \centering
    \includegraphics[width=\textwidth]{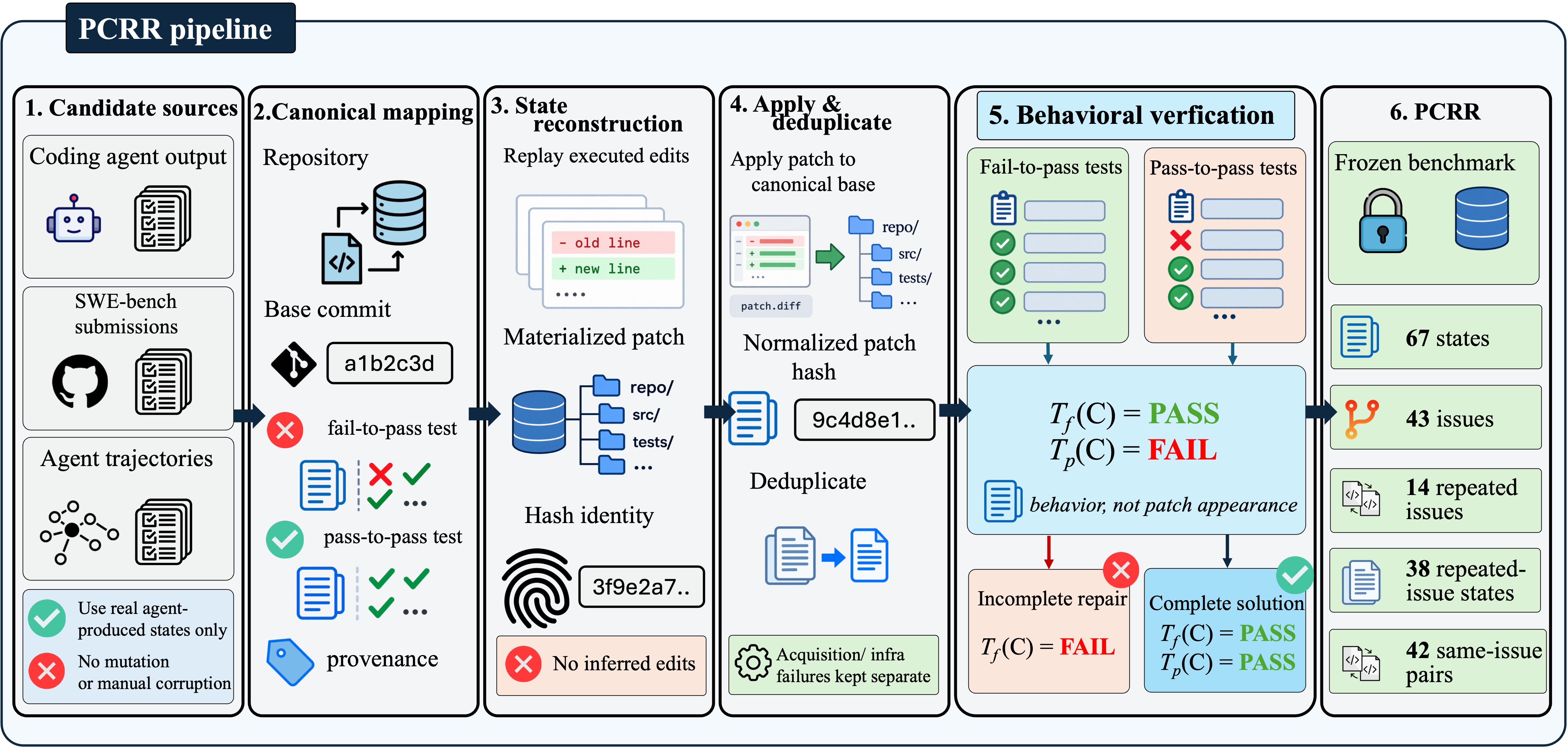}
    \caption{Construction pipeline of \emph{Repair-the-Repair}. Naturally occurring agent-produced artifacts are mapped to canonical SWE-bench tasks, reconstructed and deduplicated, and retained only when the resulting state fixes the target behavior while introducing a regression.}
    \label{fig:benchmark-pipeline}
\end{figure*}

A PCRR benchmark cannot be constructed by collecting arbitrary unsuccessful patches. Each retained instance must correspond to a repository state that was genuinely reached by a coding agent, can be reproduced from the canonical task state, and behaviorally satisfies the partial-success condition. We therefore construct \emph{Repair-the-Repair} through the pipeline illustrated in Figure~\ref{fig:benchmark-pipeline}: candidate acquisition, canonical task resolution, deterministic reconstruction, applicability and deduplication, behavioral verification, and benchmark freezing.

\paragraph{Candidate acquisition and canonical task resolution.} Let $\Omega$ denote the collection of raw agent-produced artifacts gathered from existing repair attempts, public SWE-bench submissions, and publicly released coding-agent trajectories. All candidates originate from actual agent-produced code modifications; we do not synthesize regression states through mutation or manual corruption. For trajectory sources, only executed code-changing actions are considered, while reasoning text, proposed-but-unexecuted edits, and ambiguous tool outputs are excluded. Late-stage trajectory sampling is used only as an acquisition heuristic based on trajectory position and never on downstream recovery outcomes.

Each artifact $\omega\in\Omega$ is associated with an issue identifier $I_\omega$ and resolved against a frozen canonical SWE-bench task snapshot:
\begin{equation}
\Gamma(I_\omega)
=
\left(
\mathsf{B}_{I_\omega},
\mathcal{T}_{f,I_\omega},
\mathcal{T}_{p,I_\omega}
\right),
\label{eq:canonical-task}
\end{equation}
where $\mathsf{B}_{I_\omega}$ is the canonical base repository state and $\mathcal{T}_{f,I_\omega}$ and $\mathcal{T}_{p,I_\omega}$ are the fail-to-pass and pass-to-pass test sets. The final benchmark contains 62 states associated with \texttt{SWE-bench\_Lite} task definitions and 5 with \texttt{SWE-bench\_Verified}. For reproducibility, the frozen task contract records the canonical \texttt{instance\_id}, \texttt{repo}, \texttt{base\_commit}, \texttt{FAIL\_TO\_PASS}, and \texttt{PASS\_TO\_PASS} fields. We additionally preserve source provenance, including the originating run, model, trajectory identifier, and trajectory position when available.

\paragraph{Deterministic state reconstruction.} Each artifact is reconstructed from the exact canonical base revision through
\begin{equation}
\mathsf{Rec}\!\left(
\mathsf{B}_{I_\omega},\omega
\right)
=
\left(
\Delta_\omega,\mathsf{C}_\omega
\right),
\qquad
\mathsf{C}_\omega
=
\mathsf{Apply}\!\left(
\mathsf{B}_{I_\omega},\Delta_\omega
\right),
\label{eq:reconstruction}
\end{equation}
where $\Delta_\omega$ is the materialized cumulative patch and $\mathsf{C}_\omega$ is the resulting candidate state. Submitted patches are applied directly to a clean checkout of the canonical \texttt{base\_commit}. For trajectory-derived candidates, we replay only successful deterministic code-changing actions in their recorded order and materialize the cumulative \texttt{git diff} against the same base revision. Candidates with missing or ambiguous payloads, unsuccessful tool executions, empty modifications, or non-reproducible states are rejected as acquisition failures rather than behavioral negatives.

The resulting patch is LF-normalized and re-applied to a clean checkout to verify reproducibility. This procedure ensures that all candidate states associated with the same issue are reconstructed from the same canonical starting point and are not affected by subsequent changes to the upstream repository.

\paragraph{State identity and deduplication.} Different submissions or trajectories may produce the same repository modification. We therefore identify each reconstructed candidate by the normalized patch hash
\begin{equation}
h_\omega
=
\mathsf{Hash}\!\left(
\mathsf{Norm}(\Delta_\omega)
\right),
\qquad
\omega_i\sim\omega_j
\Leftrightarrow
I_{\omega_i}=I_{\omega_j}
\land
h_{\omega_i}=h_{\omega_j}.
\label{eq:state-identity}
\end{equation}
Only one reconstructed state from each equivalence class is retained. Deduplication is completed before PCRR membership testing and is independent of all downstream recovery outcomes.

\paragraph{Behavioral membership verification.} The defining benchmark criterion is behavioral rather than syntactic. For each unique reconstructed state $\mathsf{C}_\omega$, we execute the canonical fail-to-pass and pass-to-pass test groups and obtain
\begin{equation}
\mathbf{b}(\mathsf{C}_\omega)
=
\left(
b_f(\mathsf{C}_\omega),
b_p(\mathsf{C}_\omega)
\right).
\end{equation}
A candidate is admitted to \emph{Repair-the-Repair} iff
\begin{equation}
m_{\mathrm{PCRR}}(\mathsf{C}_\omega)=1
\Leftrightarrow
\mathbf{b}(\mathsf{C}_\omega)=(1,0)
\Leftrightarrow
\begin{cases}
\mathsf{Eval}(\mathcal{T}_{f,I_\omega},\mathsf{C}_\omega)=\mathsf{PASS},\\
\mathsf{Eval}(\mathcal{T}_{p,I_\omega},\mathsf{C}_\omega)=\mathsf{FAIL}.
\end{cases}
\label{eq:pcrr-membership}
\end{equation}
Thus, every retained state has already achieved the behavior requested by the issue while introducing a regression in previously correct behavior. Candidates that still fail the target tests are incomplete repairs, whereas candidates passing both test groups are complete solutions rather than PCRR starting states.

Behavioral membership is evaluated with the SWE-bench Docker harness. Each candidate receives one canonical semantic evaluation; a retry is permitted only after an infrastructure failure and reuses the identical materialized patch. Cases whose behavioral signature cannot be resolved are excluded rather than treated as semantic negatives. No downstream recovery result is used during benchmark construction.
\begin{figure*}[t]
    \centering
    \includegraphics[width=\textwidth]{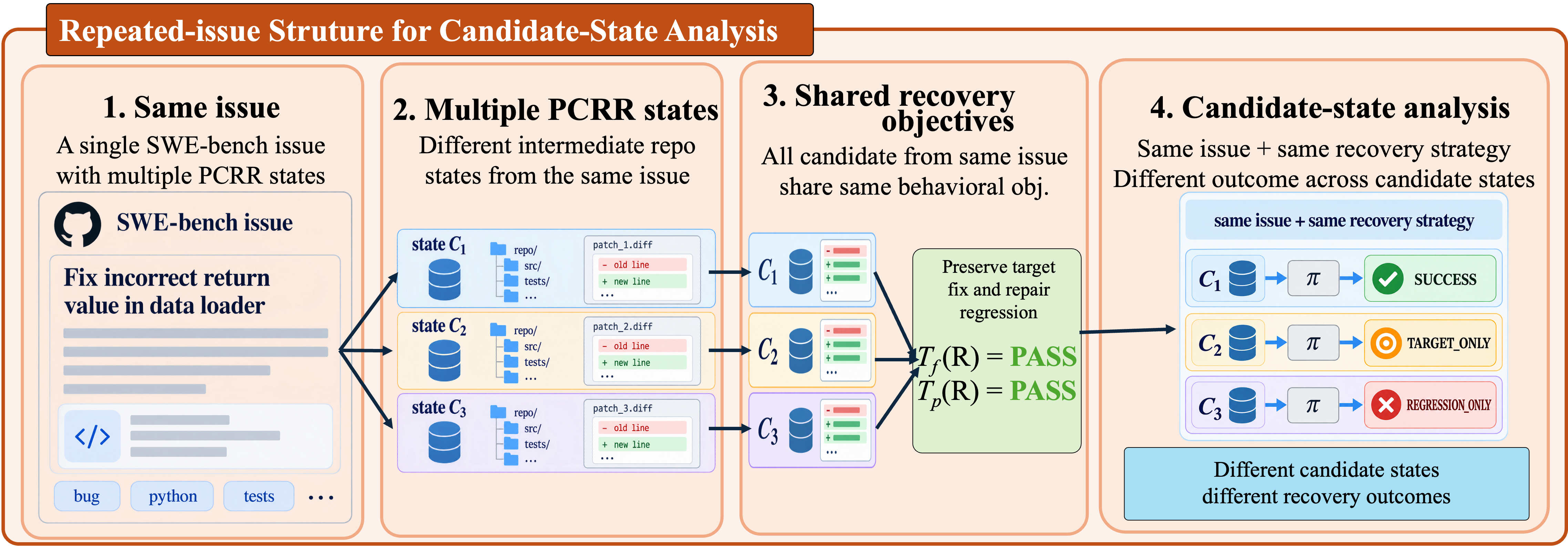}
    \caption{Repeated-issue structure for candidate-state analysis. Multiple PCRR states for the same issue share the same behavioral recovery objective but may lead the same recovery policy to different downstream outcomes.}
    \label{fig:repeated-issue}
\end{figure*}

\paragraph{Repeated-issue structure.} A key property of the benchmark is that some issues admit multiple independently generated PCRR states. For issue $I$, let
\begin{equation}
\mathcal{C}_I
=
\left\{
\mathsf{C}_\omega :
I_\omega=I,\;
m_{\mathrm{PCRR}}(\mathsf{C}_\omega)=1
\right\}.
\label{eq:issue-candidate-set}
\end{equation}
All states in $\mathcal{C}_I$ satisfy $\mathbf{b}(\mathsf{C})=(1,0)$ and share the recovery objective $\mathbf{b}(\mathsf{R})=(1,1)$, but differ in the intermediate repository state from which recovery begins. We define the repeated-issue cohort as
\begin{equation}
\mathcal{I}_{\mathrm{rep}}
=
\left\{
I:\lvert\mathcal{C}_I\rvert\geq2
\right\}.
\label{eq:repeated-issues}
\end{equation}

Figure~\ref{fig:repeated-issue} illustrates how this structure enables candidate-state analysis while holding the underlying issue and behavioral objective fixed.
The frozen \emph{Repair-the-Repair} benchmark contains 67 behaviorally verified PCRR states spanning 43 distinct issues. Fourteen issues belong to $\mathcal{I}_{\mathrm{rep}}$, comprising 38 states and 42 same-issue candidate pairs. All 67 states are used for RQ1 and RQ2, while the repeated-issue cohort is used for RQ3.

\paragraph{Benchmark scope and artifact availability.} \emph{Repair-the-Repair} is a curated challenge set for studying recovery from regression-inducing partial success rather than an estimator of how frequently such states occur in arbitrary coding-agent trajectories. The construction procedure deliberately prioritizes provenance, deterministic reconstruction, and executable behavioral verification over raw benchmark size.
An anonymized artifact is available at \url{https://huggingface.co/datasets/DataRepo/pcrr-artifact}. It contains the 67 frozen states and materialized patches, provenance metadata, canonical task contracts and base commits, reconstruction and verification scripts, recovery prompts and configurations, raw outcomes, and analysis scripts. Upon acceptance, we will release a revised archival version with permanent citation metadata.
\section{Experimental Design}
\label{sec:setup}

We evaluate controlled first-attempt recovery on all 67 states in \emph{Repair-the-Repair}. Each run starts from a behaviorally verified partial-success state $\mathsf{C}$ rather than from the canonical base repository $\mathsf{B}$ and produces exactly one recovery attempt without intermediate test feedback. This design isolates the immediate post-action recovery problem rather than end-to-end autonomous debugging. We study three questions: \textbf{RQ1} measures how often models completely recover from PCRR states; \textbf{RQ2} examines how incomplete recovery distributes across target preservation and regression repair; and \textbf{RQ3} studies whether recovery changes across different PCRR states for the same underlying issue.

\paragraph{Recovery conditions.} We compare two controlled recovery instructions. \emph{Generic Recovery} asks the model to repair the current repository while preserving the requested behavior. \emph{Effect-Aware Recovery} additionally states that the current state has already fixed the target behavior but introduced a regression, making the two PCRR obligations explicit without providing additional test feedback or revealing the correct repair. Effect-Aware Recovery is therefore a prompting condition used to characterize recovery behavior rather than a proposed repair algorithm.

\paragraph{Models and interfaces.} We evaluate Qwen3-Coder as the primary model and Gemini 3 Flash and MiniMax M2.5 as independent robustness settings. Qwen uses the original frozen edit interface, whereas Gemini and MiniMax share the same anchored edit interface designed to reduce ambiguous edit localization and brittle SEARCH/REPLACE failures. The anchored interface changes how edits are expressed but does not expose additional behavioral information. We therefore interpret comparisons across all three models as robustness evidence rather than as a controlled model ranking; Gemini and MiniMax provide the more directly comparable pair because they share the same interface.

\paragraph{Implementation details.} For each candidate, we create an isolated checkout of the canonical repository specified by its SWE-bench \texttt{repo} and \texttt{base\_commit}, apply the frozen PCRR candidate patch, and verify the resulting candidate state before invoking recovery. All model runs use temperature $0$, one generation per candidate, and no semantic retry. The generated recovery edit is materialized on top of the candidate state and evaluated using the same canonical fail-to-pass and pass-to-pass tests used during benchmark construction. Outputs that cannot be materialized or applied are labeled \textsc{Invalid}; infrastructure failures are recorded separately and may be retried only with the identical request and candidate state. No recovery result is used to modify the prompt, benchmark membership, or subsequent evaluation. Detailed model identifiers, providers, execution dates, decoding parameters, interface configurations, and exact recovery prompts are provided in Appendices.

\paragraph{Evaluation metrics.} For candidate $i$, let 
$\mathcal{O}_i=\mathsf{Out}_{\pi}(I_i,\mathsf{C}_i)$,
where $\pi$ denotes the recovery condition and $N=67$. Using the outcome taxonomy in Section~\ref{sec:problem}, we report
\begin{align}
\mathrm{Recovery@1}
&=
\frac{1}{N}\sum_{i=1}^{N}
\mathbf{1}[\mathcal{O}_i=\mathsf{Success}],
\nonumber\\
\mathrm{TFP}
&=
\frac{1}{N}\sum_{i=1}^{N}
\mathbf{1}[\mathcal{O}_i\in\{\mathsf{Success},\mathsf{TargetOnly}\}],
\nonumber\\
\mathrm{RRR}
&=
\frac{1}{N}\sum_{i=1}^{N}
\mathbf{1}[\mathcal{O}_i\in\{\mathsf{Success},\mathsf{RegressionOnly}\}],
\nonumber\\
\mathrm{Validity}
&=
\frac{1}{N}\sum_{i=1}^{N}
\mathbf{1}[\mathcal{O}_i\neq\mathsf{Invalid}].
\label{eq:metrics}
\end{align}
Recovery@1 requires both behavioral obligations to be satisfied simultaneously. Target-Fix Preservation (TFP) measures whether the requested behavior remains fixed, Regression-Repair Rate (RRR) measures whether previously correct behavior is restored, and Validity measures whether the generated edit can be behaviorally evaluated. We additionally report the five-way distribution over \textsc{Success}, \textsc{Target-Only}, \textsc{Regression-Only}, \textsc{Fail}, and \textsc{Invalid}.

\paragraph{Behavioral reference points.} Because every PCRR candidate already satisfies $\mathbf{b}(\mathsf{C})=(1,0)$, leaving it unchanged gives $\mathrm{TFP}=1$, $\mathrm{RRR}=0$, and $\mathrm{Recovery@1}=0$. Conversely, reverting completely to the canonical base gives $\mathrm{TFP}=0$, $\mathrm{RRR}=1$, and again $\mathrm{Recovery@1}=0$. PCRR therefore requires improving on both trivial endpoints by preserving the achieved target fix and repairing the introduced regression simultaneously. We accordingly interpret TFP and RRR jointly with complete recovery.

\paragraph{Statistical analysis.} Generic and Effect-Aware Recovery are evaluated on the same candidate states, enabling paired comparisons. For each model, we report differences in Recovery@1, TFP, RRR, and Validity, together with the number of candidates for which both conditions succeed, only Generic succeeds, only Effect-Aware succeeds, or neither succeeds. Uncertainty is estimated using 10,000 bootstrap resamples clustered by SWE-bench issue identifier, with percentile 95\% confidence intervals. Paired changes in complete recovery are additionally assessed using the exact McNemar test.

\paragraph{Candidate-state analysis.} RQ3 uses the repeated-issue cohort of 14 issues, 38 PCRR states, and 42 within-issue candidate pairs. Within each comparison, the issue, canonical behavioral oracle, model, and recovery condition are fixed while only the candidate state varies. We measure overall outcome divergence and distinguish \emph{validity divergence}, where candidate states differ in whether an evaluable edit is produced, from \emph{semantic divergence}, where valid recovery edits lead to different behavioral outcomes. We additionally record divergence in complete recovery, target-fix preservation, and regression repair. Because each candidate receives a single generation, these quantities characterize observed candidate-state dependence under the fixed recovery protocol rather than within-state stochastic variability.
\section{Empirical Analysis of Recovery Behavior}
\label{sec:results}

\subsection{Is Partial Success Actually Close to Solved?}
\label{sec:rq1}

\begin{figure*}[t]
\centering
\begin{tikzpicture}
\begin{axis}[
    width=0.9\textwidth,
    height=5cm,
    ybar stacked,
    bar width=15pt,
    ymin=0,
    ymax=100,
    ylabel={Outcome share (\%)},
    symbolic x coords={Q-G,Q-EA,G-G,G-EA,M-G,M-EA},
    xtick=data,
    xticklabels={Qwen\\G,Qwen\\EA,Gemini\\G,Gemini\\EA,MiniMax\\G,MiniMax\\EA},
    xticklabel style={font=\scriptsize,align=center},
    tick label style={font=\scriptsize},
    label style={font=\small},
    ymajorgrids,
    grid style={dotted},
    axis line style={draw=black!55},
    enlarge x limits=0.08,
    legend style={
        at={(0.5,-0.20)},
        anchor=north,
        legend columns=5,
        draw=none,
        font=\scriptsize,
        column sep=0.8em
    }
]
\addplot[fill=PCRRSuccess,draw=white] coordinates {(Q-G,23.9) (Q-EA,22.4) (G-G,11.9) (G-EA,20.9) (M-G,11.9) (M-EA,11.9)};
\addplot[fill=PCRRTarget,draw=white] coordinates {(Q-G,37.3) (Q-EA,29.9) (G-G,31.3) (G-EA,34.3) (M-G,22.4) (M-EA,31.3)};
\addplot[fill=PCRRRegression,draw=white] coordinates {(Q-G,3.0) (Q-EA,11.9) (G-G,3.0) (G-EA,1.5) (M-G,6.0) (M-EA,9.0)};
\addplot[fill=PCRRFail,draw=white] coordinates {(Q-G,3.0) (Q-EA,0.0) (G-G,4.5) (G-EA,3.0) (M-G,4.5) (M-EA,4.5)};
\addplot[fill=PCRRInvalid,draw=white] coordinates {(Q-G,32.8) (Q-EA,35.8) (G-G,49.3) (G-EA,40.3) (M-G,55.2) (M-EA,43.3)};
\legend{\textsc{Success},\textsc{Target-Only},\textsc{Regression-Only},\textsc{Fail},\textsc{Invalid}}
\end{axis}
\end{tikzpicture}
\caption{Recovery outcome landscape over the 67 PCRR states. Complete recovery occupies only 11.9--23.9\% of each setting. Among incomplete but evaluable recoveries, \textsc{Target-Only} is generally much more common than \textsc{Regression-Only}, while a substantial fraction of attempts additionally fail at edit applicability. G = Generic Recovery; EA = Effect-Aware Recovery.}
\label{fig:outcome-landscape}
\end{figure*}
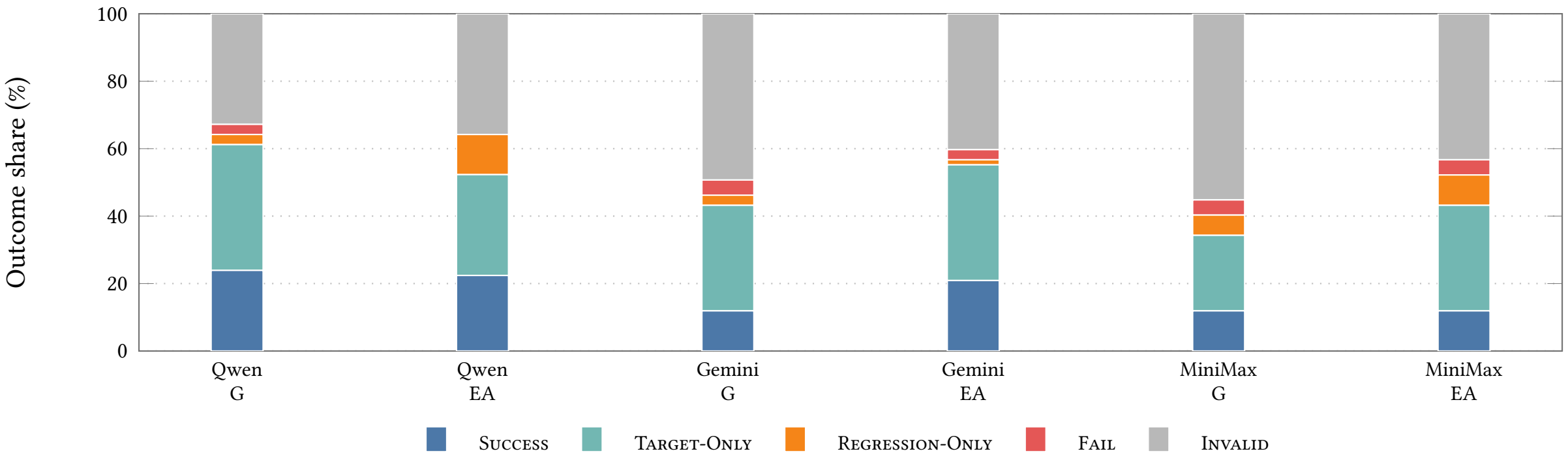

No. Figure~\ref{fig:outcome-landscape} shows the full recovery-outcome distribution for all six model--strategy settings. Complete recovery remains between 11.9\% and 23.9\%, meaning that even the strongest observed setting successfully converts fewer than one quarter of regression-inducing partial-success states into states satisfying both behavioral obligations. This is notable because PCRR does not begin from an untouched faulty repository: every candidate has already crossed an important milestone by satisfying the requested behavior before recovery starts. The remaining difficulty is therefore not simply the difficulty of solving the original issue, but of preserving already-achieved progress while repairing a side effect introduced by the preceding action.
The low Recovery@1 cannot be explained solely by failures to produce usable edits. Under Qwen Generic Recovery, 67.2\% of outputs are applicable and evaluable, yet only 23.9\% achieve complete recovery. The same separation appears under the anchored interface. Gemini produces evaluable edits for 50.7\% and 59.7\% of candidates under Generic and Effect-Aware Recovery, respectively, but reaches only 11.9\% and 20.9\% complete recovery. MiniMax similarly reaches 44.8--56.7\% applicability while Recovery@1 remains 11.9\% under both strategies. Thus, edit actuation is one source of difficulty, but a usable edit is far from sufficient: many successfully materialized recovery attempts still fail to satisfy the two behavioral constraints simultaneously.

The behavioral failures are also highly asymmetric. In every evaluated setting, TFP is substantially higher than RRR. Under Generic Recovery, TFP/RRR are 61.2/26.9 for Qwen, 43.3/14.9 for Gemini, and 34.3/17.9 for MiniMax; the same ordering persists under Effect-Aware Recovery. Figure~\ref{fig:outcome-landscape} exposes the corresponding outcome-level pattern: \textsc{Target-Only} occupies a much larger fraction of the distribution than \textsc{Regression-Only} in most settings. For example, under Generic Recovery the two outcomes are 37.3\% versus 3.0\% for Qwen, 31.3\% versus 3.0\% for Gemini, and 22.4\% versus 6.0\% for MiniMax.
This asymmetry clarifies what makes PCRR different from simply continuing an incomplete repair. Models often manage to retain the progress encoded in the candidate state, but they struggle to remove the newly created damage. Conversely, aggressively repairing the regression can disturb the already-correct target behavior. A PCRR candidate should therefore not be viewed as an ``almost solved'' issue whose remaining work is necessarily small. Its behavioral state is qualitatively different: one objective is already satisfied and must now act as a constraint on subsequent modification.

\paragraph{Finding 1.}
\emph{Partial success does not imply easy completion. PCRR exhibits two distinct sources of difficulty producing an applicable recovery edit and satisfying both behavioral obligations after actuation and complete recovery remains below 24\% even when usable edits are produced substantially more often.}

\subsection{Explicit Recovery Guidance Changes the Failure Mode}
\label{sec:rq2}

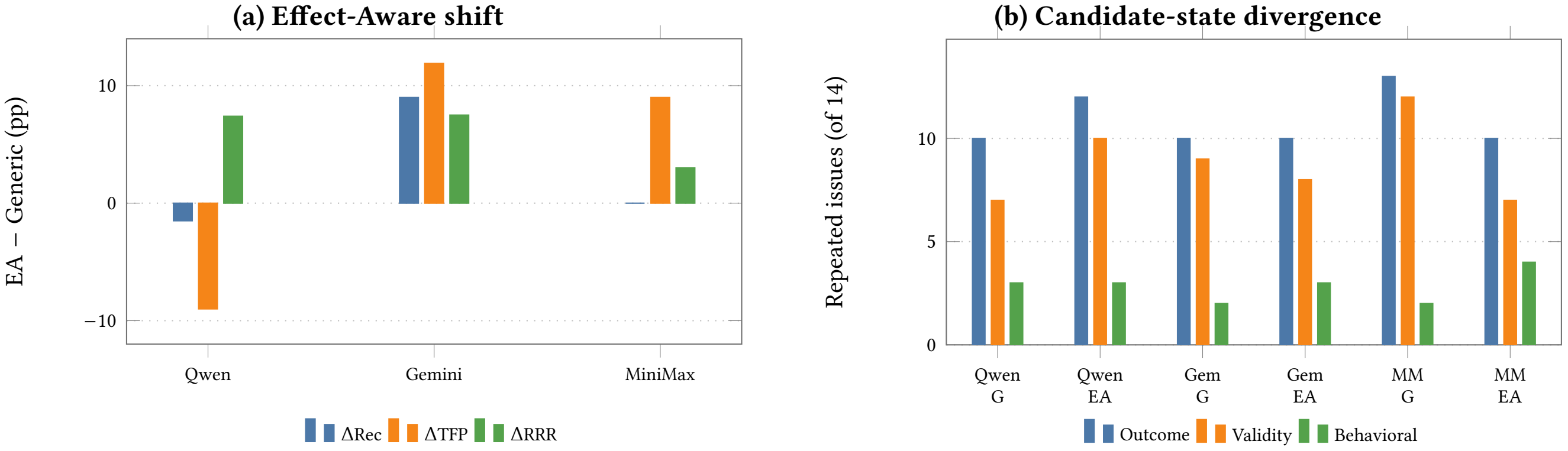
\begin{figure*}[t]
\centering
\begin{minipage}[t]{0.485\textwidth}
\centering
\textbf{(a) Effect-Aware shift}\\[-1mm]
\begin{tikzpicture}
\begin{axis}[
    width=0.98\linewidth,
    height=5.0cm,
    ybar,
    bar width=6pt,
    ymin=-12,
    ymax=14,
    ylabel={EA $-$ Generic (pp)},
    symbolic x coords={Qwen,Gemini,MiniMax},
    xtick=data,
    tick label style={font=\scriptsize},
    label style={font=\small},
    ymajorgrids,
    grid style={dotted},
    axis line style={draw=black!55},
    enlarge x limits=0.18,
    legend style={
        at={(0.5,-0.22)},
        anchor=north,
        legend columns=3,
        draw=none,
        font=\scriptsize
    }
]
\addplot[fill=PCRRBlue,draw=PCRRBlue] coordinates {(Qwen,-1.5) (Gemini,9.0) (MiniMax,0.0)};
\addplot[fill=PCRROrange,draw=PCRROrange] coordinates {(Qwen,-9.0) (Gemini,11.9) (MiniMax,9.0)};
\addplot[fill=PCRRGreen,draw=PCRRGreen] coordinates {(Qwen,7.4) (Gemini,7.5) (MiniMax,3.0)};
\legend{$\Delta$Rec,$\Delta$TFP,$\Delta$RRR}
\end{axis}
\end{tikzpicture}
\end{minipage}\hfill
\begin{minipage}[t]{0.485\textwidth}
\centering
\textbf{(b) Candidate-state divergence}\\[-1mm]
\begin{tikzpicture}
\begin{axis}[
    width=0.98\linewidth,
    height=5.0cm,
    ybar,
    bar width=4pt,
    ymin=0,
    ymax=14.8,
    ylabel={Repeated issues (of 14)},
    symbolic x coords={Q-G,Q-EA,Gem-G,Gem-EA,MM-G,MM-EA},
    xtick=data,
    xticklabels={Qwen\\G,Qwen\\EA,Gem\\G,Gem\\EA,MM\\G,MM\\EA},
    xticklabel style={font=\scriptsize,align=center},
    tick label style={font=\scriptsize},
    label style={font=\small},
    ymajorgrids,
    grid style={dotted},
    axis line style={draw=black!55},
    enlarge x limits=0.10,
    legend style={
        at={(0.5,-0.22)},
        anchor=north,
        legend columns=3,
        draw=none,
        font=\scriptsize
    }
]
\addplot[fill=PCRRBlue,draw=PCRRBlue] coordinates {
    (Q-G,10) (Q-EA,12)
    (Gem-G,10) (Gem-EA,10)
    (MM-G,13) (MM-EA,10)
};
\addplot[fill=PCRROrange,draw=PCRROrange] coordinates {
    (Q-G,7) (Q-EA,10)
    (Gem-G,9) (Gem-EA,8)
    (MM-G,12) (MM-EA,7)
};
\addplot[fill=PCRRGreen,draw=PCRRGreen] coordinates {
    (Q-G,3) (Q-EA,3)
    (Gem-G,2) (Gem-EA,3)
    (MM-G,2) (MM-EA,4)
};
\legend{Outcome,Validity,Behavioral}
\end{axis}
\end{tikzpicture}
\end{minipage}
\caption{Two complementary views of PCRR behavior. (a) Effect-Aware Recovery consistently increases regression repair, but target preservation and complete recovery respond differently across models. (b) On repeated issues, recovery outcomes frequently change across candidate states; edit validity explains much of this variation, but behavioral divergence remains when both recovery edits are evaluable.}
\label{fig:effects-and-state}
\end{figure*}

Effect-Aware Recovery consistently increases the observed regression-repair rate, but it does not induce a common performance shift across models. Figure~\ref{fig:effects-and-state}a reports Effect-Aware minus Generic differences in the three behavioral metrics. Qwen gains $+7.4$ percentage points in RRR but loses $9.0$ points in TFP, leaving complete recovery essentially unchanged at $-1.5$ points. Gemini behaves differently: TFP increases by $+11.9$ points, RRR by $+7.5$ points, and Recovery@1 by $+9.0$ points. MiniMax also improves both component objectives, with $+9.0$ points in TFP and $+3.0$ points in RRR, yet complete recovery remains unchanged.
The outcome distributions reveal that these metric changes correspond to qualitatively different redistributions of recovery behavior. For Qwen, \textsc{Target-Only} decreases from 37.3\% to 29.9\%, while \textsc{Regression-Only} increases from 3.0\% to 11.9\%. Effect-Aware Recovery therefore shifts unsuccessful attempts toward repairing previously correct behavior, but some of that is paid for by loss of the target fix. This explains why higher RRR does not translate into higher complete recovery. Under Gemini, by contrast, Success increases from 11.9\% to 20.9\% while applicability also improves, indicating that the explicit two-objective instruction helps convert a subset of previously unsuccessful states into full recoveries rather than merely moving failures from one category to another. MiniMax exhibits a third pattern: both component metrics and applicability improve, yet the number of complete recoveries.

The paired candidate-level analysis makes these distinctions sharper. For Qwen, six candidates succeed only under Effect-Aware Recovery while seven succeed only under Generic Recovery, giving an exact McNemar test of $p=1.0$. The two instructions therefore solve partly different states without producing a net improvement in complete recovery. Gemini is strongly directional: eight candidates succeed under both conditions, none succeed only under Generic Recovery, and six succeed only under Effect-Aware Recovery. The exact McNemar test gives $p=0.03125$, while the issue-clustered bootstrap estimates $\Delta\mathrm{Rec}=+9.0$ percentage points with a 95\% confidence interval of $[+1.5,+17.6]$. MiniMax again differs: four candidates succeed only under Generic Recovery and four only under Effect-Aware Recovery, yielding $p=1.0$. Taken together, these three response patterns argue against interpreting Effect-Aware Recovery as a universally better prompting strategy. Its consistent effect is narrower but more informative: explicitly representing the regression objective changes how the model allocates effort across the two behavioral obligations. Whether this redistribution produces a trade-off, a true increase in complete recovery, or only improvements in intermediate properties depends on the model/interface setting. This reinforces the view of PCRR as a multi-objective recovery problem.

\paragraph{Finding 2.}
\emph{Explicit recovery guidance systematically changes where recovery lands in the PCRR outcome space, but improving regression repair alone is insufficient. The interaction between target preservation and regression repair is model dependent, and only some redistributions produce additional complete recoveries.}
\subsection{The Intermediate State Changes What Can Be Recovered}
\label{sec:rq3}

The repeated-issue cohort provides the strongest test of the patch-conditioned hypothesis as it holds underlying task fixed. Candidate states for same issue share the natural-language specification, canonical base repository, behavioral oracle, and PCRR condition $\mathbf{b}(\mathsf{C})=(1,0)$; under fixed model and recovery condition, hence the main varying factor is the intermediate repository state produced by preceding action. If recoverability were determined by the issue alone, these states should induce similar downstream outcomes.

Figure~\ref{fig:effects-and-state}b shows otherwise. Candidate-state divergence appears across all three settings. For Gemini, recovery outcomes differ across states for 10 of the 14 repeated issues under both Generic and Effect-Aware Recovery. MiniMax shows divergence for 13 issues under Generic Recovery and 10 under Effect-Aware Recovery, while Qwen exhibits same qualitative pattern. Much of this variation is associated with edit validity: the corresponding validity-divergent counts are 9 and 8 issues for Gemini and 12 and 7 for MiniMax. Thus, even for the same issue and recovery condition, one intermediate state may permit an evaluable recovery edit while another does not.

Validity differences, however, do not explain the entire effect. Restricting attention to evaluable recoveries still yields behavioral divergence for 2 and 3 Gemini issues under Generic and Effect-Aware Recovery and for 2 and 4 MiniMax issues, respectively; the Qwen setting likewise retains valid-only behavioral divergence. Complete-recovery status itself changes across candidate states for 2 and 3 Gemini issues and 1 and 2 MiniMax issues. These cases are particularly informative because the issue, oracle, model, and recovery condition remain fixed while only the recovery starting state changes.
The qualitative cases make this dependence concrete. For \texttt{django\_\_django-11910} under Generic Recovery, two verified PCRR states lead to opposite incomplete-recovery outcomes: one produces \textsc{Target-Only}, while the other produces \textsc{Regression-Only}. A similar contrast appears for \texttt{matplotlib\_\_matplotlib-23987} under Effect-Aware Recovery. In both cases, the recovery edits are evaluable and starting states satisfy the same PCRR condition, yet different behavioral obligations survive. The intermediate state created by the preceding action therefore affects both whether recovery can be enacted and what behavior survives once an edit is successfully produced.

We further examine whether recovery difficulty can be explained by patch size and test-count descriptors in Appendix C. The exploratory analysis finds no consistent association across recovery conditions, suggesting that coarse structural measures alone are insufficient to characterize the observed differences in recoverability.

\paragraph{Finding 3.}
\emph{Recoverability is a property of the issue--state pair rather than the issue alone. Candidate-state dependence appears both in edit validity and in behavioral outcomes among valid recoveries; in the strongest cases, changing only the intermediate state changes whether complete recovery succeeds.}

\section{Discussion, Limitations, and Conclusion}
\label{sec:discussion}

\paragraph{Agent resilience beyond terminal correctness.}
Our results support a broader view of coding-agent reliability. Standard issue-resolution evaluation asks whether an agent eventually reaches a correct repository state, whereas PCRR examines what happens after an action that makes genuine progress while introducing new damage. The low full-recovery rates show that preserving an achieved fix while repairing its side effects is a distinct capability. The repeated-issue analysis adds an agentic dimension: because agents modify their own environment, subsequent recoverability is partly shaped by previous actions. Same issue can therefore induce different recovery problems depending on the intermediate state reached.
\paragraph{Implications for recovery mechanisms.}
Effective recovery should distinguish achieved fixes from newly introduced regressions and identify which modifications must be preserved or revised. Effect-Aware guidance changes recovery behavior but does not consistently improve complete recovery. Divergence in edit validity further highlights the importance of reliable localization and actuation, while behavioral divergence motivates state-aware recovery mechanisms.

\paragraph{Limitations.}
\emph{Repair-the-Repair} is a curated challenge set of 67 states rather than a prevalence study, and RQ3 contains 14 repeated issues. Recovery uses one generation without iterative test feedback, so our results characterize controlled first-attempt recovery rather than complete autonomous debugging. Qwen uses a different edit interface, precluding a controlled three-model ranking. In addition, membership and outcomes depend on the SWE-bench test oracle, and latent test flakiness or untested semantic effects may be invisible. These limitations motivate larger repeated-state benchmarks and feedback-enabled multi-step recovery.

\paragraph{Conclusion.}
We introduced PCRR and \emph{Repair-the-Repair} to evaluate recovery from regression-inducing partial success. Across three model settings, complete recovery remains difficult, incomplete outcomes exhibit behavioral asymmetry, and recoverability varies across states of the same issue. These findings establish post-action recovery as a complementary dimension of coding-agent reliability: agents must not only make progress but also recover safely from the imperfect states created by their own actions.

\bibliographystyle{ACM-Reference-Format}
\bibliography{sample}
\clearpage
\appendix

\section{Model and Interface Configuration}
\label{app:model-config}
All model calls were made through the OpenRouter Chat Completions API.
For Qwen, we use \texttt{qwen/qwen3-coder}; for Gemini, we use
\texttt{google/gemini-3-flash-preview}; and for MiniMax, we use
\texttt{minimax/minimax-m2.5}. Qwen results were finalized during
October 1--5, 2026; Gemini and MiniMax robustness runs were executed
on October 5, 2026.

For Qwen and Gemini, we set $\mathrm{temperature}=0$ and
$\texttt{max\_tokens}=2600$. For MiniMax, we set
$\mathrm{temperature}=0$, $\texttt{max\_tokens}=5200$, and enabled the
reasoning mode required by its OpenRouter endpoint. The larger
completion limit accommodates reasoning tokens, which consume the same
completion-token budget. Generic and Effect-Aware conditions use the
identical MiniMax budget. All runs use a 4,000-token context budget and
a 6,000-token candidate-patch budget. No top-$p$, frequency penalty, or
presence penalty is explicitly set. Cross-model comparisons are
therefore reported as robustness checks rather than
token-budget-controlled model rankings.

The experiment configuration records \texttt{seed}=42 for deterministic
case selection and offline statistical analysis. However, this seed is
not sent as an inference parameter: the OpenRouter interface used here
does not expose a fixed generation seed or an immutable backend model
snapshot for these calls. Consequently, $\mathrm{temperature}=0$
should be interpreted as a stability setting rather than a guarantee
of bit-for-bit reproducibility. We release the exact prompts,
configuration files, raw responses, parsed edits, and per-candidate
evaluation outcomes to permit independent auditing.

We also ran \texttt{deepseek/deepseek-v3.2} through OpenRouter with
$\mathrm{temperature}=0$, $\texttt{max\_tokens}=2600$, and the same
context and editing budgets. Because 44 of its 134 requests ended in
provider or transport infrastructure failures, we report this trial
separately and do not treat it as a clean cross-model robustness
comparison.
\section{Recovery Prompts}
\label{app:recovery-prompts}

The verbatim frozen prompt templates, model configurations, parser, and
raw outputs are included in the artifact at:

\textcolor{blue}{
\url{https://huggingface.co/datasets/DataRepo/pcrr-artifact}}

The artifact contains the exact Generic and Effect-Aware templates used
for each evaluated model.
Across all conditions, the model receives the issue statement and the
original regression-inducing candidate patch, then produces at most one
one-shot recovery response in deterministic SEARCH/REPLACE form:
\begin{verbatim}
FILE: path/to/file.py
<<<<<<< SEARCH
exact source text
=======
replacement source text
>>>>>>> REPLACE
\end{verbatim}

The evaluator parses these blocks, rejects invalid paths and
non-unique or non-matching SEARCH strings, applies each accepted
replacement once, and computes the final patch using \texttt{git diff}.
No prompt reveals SWE-bench test identifiers, evaluator outputs, gold
patches, or benchmark labels.

Generic Recovery receives local source context. Effect-Aware Recovery
additionally receives changed-symbol information, patch-effect labels,
and structural effect-aware context, while retaining the same one-shot
editing contract. Qwen3-Coder uses the original frozen interface.
Gemini 3 Flash and MiniMax M2.5 use a shared anchored variant in which
SEARCH text must be copied verbatim from mechanically extracted base
source anchors. This interface is held fixed between Generic and
Effect-Aware conditions within each model. Full prompt text is released
for exact reproduction; cross-model comparisons are interpreted as
robustness evidence rather than a controlled interface-identical model
ranking.

\section{What Makes a PCRR State Difficult?}
\label{app:regression-difficulty}

\paragraph{Difficulty descriptors and protocol.}
We conduct a post-hoc analysis to examine whether recovery difficulty can be explained by coarse structural properties of the preceding patch or the associated test workload. Using all 67 frozen PCRR states and the Qwen3-Coder outcomes, we consider five descriptors: the number of modified files, diff hunks, and added or deleted lines in the candidate patch, together with the recorded \texttt{FAIL\_TO\_PASS} (F2P) and \texttt{PASS\_TO\_PASS} (P2P) test counts. These descriptors are obtained independently of recovery outcomes. We compare successful and unsuccessful recoveries under Generic and Effect-Aware Recovery, where non-success includes \textsc{Target-Only}, \textsc{Regression-Only}, \textsc{Fail}, and \textsc{Invalid}. Associations with Recovery@1 are measured using Spearman's rank correlation, both state-weighted and issue-balanced. All 95\% confidence intervals are estimated using 10,000 issue-cluster bootstrap resamples (seed 42), preserving candidate-state clustering within each issue.

\begin{table*}[t]
\centering
\caption{Exploratory analysis of candidate difficulty using Qwen3-Coder on 67 PCRR states. Descriptive statistics are median [IQR]. Correlations are Spearman's $\rho$ with issue-cluster bootstrap 95\% confidence intervals. State-weighted estimates retain all candidate states, whereas issue-balanced estimates give each of the 43 issues equal weight. G = Generic Recovery; EA = Effect-Aware Recovery.}
\label{tab:regression-difficulty}

\setlength{\tabcolsep}{4pt}
\begin{tabular}{llcccc}
\toprule
Condition & Descriptor & Success & Non-success & State-weighted $\rho$ [95\% CI] & Issue-balanced $\rho$ [95\% CI] \\
\midrule
G & Files changed & 1.0 [1.0, 1.2] & 1.0 [1.0, 1.0] & 0.03 [-0.19, 0.26] & 0.14 [-0.16, 0.46] \\
G & Diff hunks & 2.5 [2.0, 6.0] & 3.0 [2.0, 4.0] & 0.02 [-0.20, 0.26] & 0.13 [-0.19, 0.45] \\
G & Lines changed & 27.0 [6.8, 55.2] & 9.0 [4.0, 27.5] & 0.20 [-0.01, 0.39] & 0.37 [0.10, 0.60] \\
G & F2P tests & 146.0 [71.2, 371.5] & 93.0 [79.5, 154.0] & 0.16 [-0.17, 0.42] & 0.10 [-0.25, 0.42] \\
G & P2P tests & 4519.0 [573.2, 8039.8] & 2988.0 [645.5, 6937.5] & 0.06 [-0.20, 0.34] & 0.09 [-0.24, 0.40] \\
\midrule
EA & Files changed & 1.0 [1.0, 3.0] & 1.0 [1.0, 1.0] & 0.25 [-0.06, 0.52] & 0.29 [-0.05, 0.61] \\
EA & Diff hunks & 2.0 [2.0, 4.5] & 3.0 [2.0, 4.5] & -0.04 [-0.27, 0.18] & -0.07 [-0.36, 0.25] \\
EA & Lines changed & 10.0 [4.5, 214.5] & 10.5 [5.0, 29.5] & 0.11 [-0.15, 0.37] & 0.23 [-0.09, 0.52] \\
EA & F2P tests & 154.0 [68.5, 437.0] & 92.5 [80.2, 154.0] & 0.16 [-0.14, 0.41] & 0.15 [-0.19, 0.49] \\
EA & P2P tests & 726.0 [197.0, 6747.0] & 3776.5 [1502.0, 7553.0] & -0.12 [-0.36, 0.19] & -0.03 [-0.40, 0.33] \\
\bottomrule
\end{tabular}
\end{table*}

\paragraph{Structural complexity and recoverability.}
Table~\ref{tab:regression-difficulty} reveals no consistent monotonic relationship between these descriptors and successful recovery across the two conditions. The number of modified files and diff hunks exhibits weak or imprecisely estimated associations, while the test-count associations also have confidence intervals spanning zero. A notable exception is the number of changed lines under Generic Recovery, which exhibits a positive issue-balanced correlation with success ($\rho=0.37$, 95\% CI $[0.10,0.60]$). The corresponding state-weighted association is weaker ($\rho=0.20$, 95\% CI $[-0.01,0.39]$), and the pattern does not persist clearly under Effect-Aware Recovery. These exploratory results do not support a simple interpretation in which larger candidate patches are necessarily more difficult to recover. However, the small, clustered sample and multiple post-hoc comparisons also preclude strong claims that structural complexity is unrelated to recovery success.

\paragraph{Behavioral effects beyond patch size.}
Every retained PCRR state satisfies the same initial behavioral signature $\mathbf{b}(\mathsf{C})=(1,0)$, indicating that its preceding patch achieved the target fix while introducing a regression. The recovery outcome can be further characterized by the effect indicators
\begin{equation}
\mathbf{e}_{i,\pi}
=
\bigl(b_f(\mathsf{R}_{i,\pi}),b_p(\mathsf{R}_{i,\pi})\bigr),
\label{eq:recovery-effect-indicators}
\end{equation}
for evaluable recovery edits. These indicators distinguish preservation of the achieved fix from repair of the introduced regression, but are observed outcomes rather than pre-recovery difficulty predictors. Moreover, candidate states belonging to the same SWE-bench issue share identical test specifications and therefore identical test-count descriptors, yet RQ3 identifies different recovery outcomes within such groups. Test-set size and the initial binary behavioral signature thus cannot account for the observed within-issue divergence.

\paragraph{Implications for semantic difficulty.}
The remaining variation suggests that recovery difficulty cannot be characterized adequately by syntactic size or test counts alone. Potentially important factors include whether the target fix and introduced regression affect shared program logic, whether their responsible code regions overlap, and whether repairing the regression requires selectively preserving parts of the preceding edit. These mechanisms are not directly measured in the present audit. Identifying them would require finer-grained dependency analysis, edit-effect attribution, and controlled evaluation of candidate-to-recovery transitions. Accordingly, this analysis should be interpreted as an exploratory characterization of coarse difficulty proxies rather than a causal explanation or validated predictive model of PCRR recoverability.

\end{document}